\documentclass[conference,a4paper]{IEEEtran}
\usepackage{amsmath,amssymb,amsthm,bm,mathrsfs,url}

\newtheorem{corollary}{Corollary}
\newtheorem{lemma}{Lemma}
\newtheorem{proposition}{Proposition}
\newtheorem{theorem}{Theorem}
\theoremstyle{remark}
\newtheorem{remark}{Remark}

\title{Narrowing the Fourth-Order Gap for the Gaussian Channel under a Maximal-Power Constraint}
\author{
\IEEEauthorblockN{Giorgio Taricco}
\IEEEauthorblockA{Politecnico di Torino (DET), 10129 Torino, Italy \\
taricco@polito.it}
}
\begin{document}
\maketitle
\begin{abstract}
For the real AWGN channel under a maximal-power constraint, the best known bounds on $\log M^*_{\max}(n,\varepsilon,P)$ agree up to the fourth-order term $S(P)\,Q^{-1}(\varepsilon)^2$ but leave a gap of $1+\kappa(P)$ nats in the constant term, where $\kappa(P)=\frac12\log(1+\frac P2)-\frac{P}{2(2+P)}$.
The two parts of the gap have different origins.
The single nat is an achievability loss caused by the union bound in random spherical coding.
The $\kappa(P)$ nats are a converse loss: the upper bound uses a Gaussian auxiliary output distribution, because Shannon's cone-packing bound was available only for equal-energy codes.
With a rotation-invariant auxiliary distribution tilted towards the power shell, the cone-packing bound extends to maximal-power codes up to an exponentially small perturbation of the error probability, which changes the bound by an exponentially small number of nats.
This recovers the equal-energy upper constant.
On the achievability side, the exact error probability of random spherical codes under ML decoding shows that the union-bound nat can be replaced by the Euler--Mascheroni constant $\gamma_{\rm E}\approx0.577$.
The gap thus narrows from $1+\kappa(P)$ to $\gamma_{\rm E}$.
Exact numerical evaluation of the bounds supports these values.
Finally, two-shell constellations whose inner radius is above an explicit threshold cannot beat the cone-packing bound of the outer shell.
More generally, the cone-packing bound for equal-energy codes bounds maximal-power codes up to an exponentially small term, so both remaining bounds are expressed through equal-energy quantities.
\end{abstract}


\section{Introduction}

For a fixed error probability $\varepsilon$, the maximal number of messages $M^*_{\max}(n,\varepsilon,P)$ that can be sent over $n$ uses of the real AWGN channel with maximal power $P$ is known up to the fourth-order term $S(P)\,Q^{-1}(\varepsilon)^2$ \cite{YKE}.
The exact constant term remains unknown: the previously established upper and lower bounds differ by $1+\kappa(P)$ nats, with $\kappa(P)$ given in \eqref{eq:kappa}.
This work identifies where the two parts of this gap come from and narrows it to $\gamma_{\rm E}\approx0.577$ nats. The main result is a converse, which removes $\kappa(P)$.

For codes whose codewords have constant energy $nP$, Shannon's cone-packing converse \cite{Shannon59} has long been the tightest known bound \cite{VV,YKE}; it coincides with the minimax meta-converse \cite{PPV10}, whose saddle point is attained by uniform distributions on the sphere \cite[Sec.~VI-F]{Polyanskiy13}.
Maximal-power codes have been handled either by the one-dimensional lifting $M^*_{\max}(n,\varepsilon,P)\le M^*_{\rm eq}(n+1,\varepsilon,P)$ \cite[Lemma~39]{PPV10}, \cite[Sec.~VI-F]{Polyanskiy13}, or by the meta-converse with an i.i.d.\ Gaussian auxiliary distribution, which holds directly for maximal-power codes \cite[Th.~3]{VV}.
Cone packing does not hold exactly under the maximal-power constraint: for $n=2$, $15$-PSK plus the origin beats it \cite{VV}.
Nevertheless, we show that it holds asymptotically: maximal-power codes obey the cone-packing bound up to an exponentially small perturbation of the error probability, hence up to an exponentially small number of nats.
The fourth-order bounds of \cite{YKE} use the Gaussian auxiliary distribution on the converse side and Shannon's random-coding bound on the achievability side.
The resulting gap is not negligible at high SNR: $\kappa(P)$ grows like $\frac12\log P$ and is about $1.5$ nats at $20$~dB.

For random spherical codes, the constant $\gamma_{\rm E}$ also appears in \cite{RSC}, where the SNR tends to infinity at fixed $n$: the limiting rate gap to the cone-packing converse is $\gamma_{\rm E}/n$ nats to leading order in $n$.
Here, $P$ is fixed and $n\to\infty$.
In this regime, the constant $\gamma_{\rm E}$ also appears in the recent draft \cite{Mergen26}, with a different proof; \cite{Mergen26} also shows that the cone-packing bound for equal-energy codes can be lowered by at least $0.0529$ nats.
For maximal-power codes, \cite{Mergen26} improves the converse only conditionally; this is the case addressed by our main result.

Section~\ref{sec:known} reviews the known expansion and recalls the Gaussian-auxiliary meta-converse of \cite{VV,YKE}.
It shows that the $\kappa(P)$ nats are a converse loss caused by the Gaussian auxiliary distribution, and that the single nat is an achievability loss caused by the union bound.
Section~\ref{sec:channelmodel} defines the channel model and $M^*_{\max}$, and writes the ML error in terms of the codewords.
Section~\ref{sec:improved} shows that, with an auxiliary distribution tilted towards the power shell and at the price of exact validity at finite $n$, maximal-power codes obey the cone-packing bound up to an exponentially small term, and evaluates the exact error of random spherical codes.
Section~\ref{sec:implications} discusses the consequences, including the fact that two-shell constellations cannot exceed the cone-packing constant, and the remaining gap.

\section{Known finite-blocklength results}\label{sec:known}

All logarithms in this paper are natural.
For the real AWGN channel under the maximal-power constraint, let
\[
C(P)=\frac12\log(1+P),~
V(P)=\frac{P(2+P)}{2(1+P)^2},~
q=Q^{-1}(\varepsilon),
\]
where $Q(x)=\int_x^\infty\varphi(t)\,dt$ and $\varphi(t)=e^{-t^2/2}/\sqrt{2\pi}$.
The third-order expansion has the established form
\[
\log M^*_{\max}(n,\varepsilon,P)
=nC(P)-\sqrt{nV(P)}\,q+\frac12\log n+O(1).
\]
More precisely, the fourth-order bounds of \cite[Th.~5]{YKE} give
\begin{equation}\label{eq:bounds}
\begin{aligned}
n&C(P)-\sqrt{nV(P)}\,q+\frac12\log n
+S(P)q^2+\underline B(P)\\
&\qquad+O(n^{-1/2})\\
&\le \log M^*_{\max}(n,\varepsilon,P)\\
&\le
nC(P)-\sqrt{nV(P)}\,q+\frac12\log n+S(P)q^2+\overline B(P)\\
&\qquad+O(n^{-1/2}),
\end{aligned}
\end{equation}
where (cf.\ \cite[eqs.~(95)--(97)]{YKE})
\begin{subequations}\label{eq:coeff}
\begin{align}
S(P)&=\frac{6+6P+4P^2+P^3}{6(1+P)^2(2+P)},\\
\underline B(P)&=\overline B_{\rm eq}(P)-1,\\
\overline B(P)&=\overline B_{\rm eq}(P)+\kappa(P).
\end{align}
\end{subequations}
Here, $\overline B_{\rm eq}(P)$ is the constant term of Shannon's cone-packing converse~\cite{Shannon59} for equal-energy codes \cite[Sec.~VI-C]{YKE},
\begin{equation}\label{eq:Beq}
\overline B_{\rm eq}(P)=\frac{P(5P+9)}{6(1+P)(2+P)}+\frac12\log\frac{2\pi P}{(1+P)^2},
\end{equation}
and
\begin{equation}\label{eq:kappa}
\kappa(P)=\frac12\log\Bigl(1+\frac P2\Bigr)-\frac{P}{2(2+P)}\ge0.
\end{equation}
The width of the bracket in \eqref{eq:bounds} is therefore $1+\kappa(P)$.

The two components of the width have different origins, and they sit on different sides of the bracket.
The lower constant comes from Shannon's random-coding bound for equal-energy codes, evaluated with a threshold union bound \cite[Sec.~VI-A]{YKE}; it applies to the maximal-power constraint because an equal-energy code is a maximal-power code.
Relative to the cone-packing constant, it loses one nat.
The upper constant comes from the meta-converse with a Gaussian auxiliary output distribution, which holds directly for maximal-power codes \cite[Th.~3]{VV}, \cite[Sec.~VI-B]{YKE}.
Relative to the cone-packing constant, it loses $\kappa(P)$ nats.
Cone packing itself applies only to equal-energy codes.
The standard way to transfer it to maximal-power codes is the one-dimensional lifting $M^*_{\max}(n,\varepsilon,P)\le M^*_{\rm eq}(n+1,\varepsilon,P)$ \cite[Lemma~39]{PPV10}, \cite[Sec.~VI-F]{Polyanskiy13}; with its refinement $M^*_{\max}(n,\varepsilon,P)\le M^*_{\rm eq}(n+1,\varepsilon,\frac{nP}{n+1})$ \cite[eq.~(23)]{VV}, it gives the larger upper constant $\overline B_{\rm eq}(P)+C(P)-\frac{P}{2(1+P)}$ \cite[Sec.~VI-C]{YKE}.
Hence, the one nat is an achievability loss and $\kappa(P)$ is a converse loss.

Section~\ref{sec:improved} shows that neither loss is intrinsic: cone packing extends to maximal-power codes without lifting, and $1$ nat can be replaced by $\gamma_{\rm E}\approx0.5772$ (Euler--Mascheroni constant).

\subsection{Gaussian-auxiliary meta-converse: $S(P)$ and $\overline B(P)$}

For reference, we recall how $S(P)$ and $\overline B(P)$ are obtained in \cite[Sec.~VI-B]{YKE}.
In the meta-converse \cite[Th.~27]{PPV10}, the coding problem is compared with a binary hypothesis test between the true channel law $\mathcal N(\bm x,I_n)$ of the output given the codeword $\bm x$ and an auxiliary output distribution $Q_{\bm Y}$, under which the output does not depend on the transmitted codeword.
$Q_{\bm Y}$ is not the output distribution induced by the code but a free parameter of the bound: any choice gives a valid converse, and the choice determines its tightness.
Here, $Q_{\bm Y}=\mathcal N(\bm 0,\sigma_n^2I_n)$ with
\[
\sigma_n^2=1+P+\delta_n .
\]
Since this law is rotation invariant, the test depends on the codeword only through $\|\bm x\|$, which leads to \eqref{eq:mc}.
For probability measures $P_0,Q_0$ on $\mathbb{R}^n$ and $\alpha\in[0,1]$, let
\[
\beta_\alpha(P_0,Q_0)=\inf_{T:\,\int T\,dP_0\ge\alpha}\int T\,dQ_0,
\]
where $T$ ranges over measurable functions $\mathbb{R}^n\to[0,1]$.
Here $T(\bm y)$ is the probability that a (possibly randomized) binary hypothesis test decides for $P_0$ when $\bm y$ is observed.
The \emph{type-I error} $1-\int T\,dP_0$ is the probability of deciding for $Q_0$ when the observation is drawn from $P_0$; the \emph{type-II error} $\int T\,dQ_0$ is the probability of deciding for $P_0$ when the observation is drawn from $Q_0$.
Thus, $\beta_\alpha(P_0,Q_0)$ is the minimal type-II error among tests whose type-I error is at most $1-\alpha$.
For a deterministic test, $T=\bm 1_A$ and the two errors are $1-P_0(A)$ and $Q_0(A)$.
The map $\alpha\mapsto\beta_\alpha(P_0,Q_0)$ is nondecreasing and convex, and by the Neyman--Pearson lemma the infimum is attained by a likelihood-ratio test.
By \cite[Th.~3]{VV} (monotonicity of the test in the codeword energy and convexity in the error level), for every $\sigma_n^2\ge1$ and every $\bm x\in\mathbb{R}^n$ with $\|\bm x\|^2=nP$,
\begin{equation}\label{eq:mc}
M^*_{\max}(n,\varepsilon,P)\le
\frac1{\beta_{1-\varepsilon}\bigl(\mathcal N(\bm x,I_n),\mathcal N(\bm 0,\sigma_n^2I_n)\bigr)}.
\end{equation}
Taking $\bm x=\sqrt P\,(1,\ldots,1)^{\mathsf T}$, the log-likelihood ratio is a sum of $n$ i.i.d.\ terms; for a single term $\ell$, evaluated under the true output law, the mean, variance, and third central moment are \cite[eqs.~(267)--(269)]{YKE}
\begin{align*}
D(P,\delta_n)&=\mathbb{E}[\ell]=C(P+\delta_n)-\frac{\delta_n}{2(1+P+\delta_n)},\\
V(P,\delta_n)&=\operatorname{Var}(\ell)=\frac{P^2+2P\delta_n+2P+\delta_n^2}{2(1+P+\delta_n)^2},\\
\mu_3(P,\delta_n)&=\mathbb{E}[(\ell-\mathbb{E}[\ell])^3]=-\frac{P^2(3+P)}{(1+P)^3}+O(\delta_n).
\end{align*}
At $\delta_n=0$, these reduce to $D=C(P)$, $V=V(P)$, and
\begin{equation}\label{eq:mu3}
\frac{\mu_3(P,0)}{6V(P)}=-\frac{P(3+P)}{3(1+P)(2+P)}.
\end{equation}

The expansion of $-\log\beta_{1-\varepsilon}$ in the central-limit regime \cite[Th.~18]{Moulin17}, \cite[eq.~(272)]{YKE}\footnote{The result \cite[Th.~18]{Moulin17} is stated for a fixed sequence of component distributions; as in \cite[Sec.~VIII]{Moulin17} and \cite[Sec.~VI-B]{YKE}, it is applied here with an auxiliary variance that depends on $n$.} consists of $nD-\sqrt{nV}\,q$, the Cornish--Fisher correction of the Neyman--Pearson threshold \cite{FisherCornish60,Hall92},
\begin{equation}\label{eq:CF}
\frac{\mu_3}{6V}(q^2-1),
\end{equation}
and the term $\frac12\log(2\pi nV)+\frac12q^2$, which comes from the strong large-deviation asymptotics of the type-II error at the threshold \cite[Prop.~17]{Moulin17}.
Allowing the auxiliary variance to vary at the $n^{-1/2}$ scale gives, after Taylor expansion \cite[eq.~(273)]{YKE}, for $F(\delta_n)=-\log\beta_{1-\varepsilon}$,
\begin{equation}\label{eq:Fexp}
\begin{aligned}
&F(\delta_n)
= nC(P)-\sqrt{nV(P)}\,q+\frac12\log n
+\frac{n\delta_n^2}{4(1+P)^2}\\
&+\frac{\sqrt n\,\delta_n q}{(1+P)^2}
\sqrt{\frac{P}{2(2+P)}}
+\left[\frac{\mu_3(P,0)}{6V(P)}(q^2-1)
+\frac12q^2\right]\\
&+\frac12\log\bigl(2\pi V(P)\bigr)+o(1).
\end{aligned}
\end{equation}
Minimizing \eqref{eq:Fexp} with respect to $\delta_n$ yields
\begin{equation}\label{eq:deltaopt}
\delta_n^*=-\frac{q}{\sqrt n}\sqrt{\frac{2P}{2+P}},
\end{equation}
and the $\delta_n$-dependent part of \eqref{eq:Fexp} takes the value
\begin{equation}\label{eq:minval}
-\frac{P}{2(1+P)^2(2+P)}q^2.
\end{equation}
The $q$-independent terms in \eqref{eq:Fexp}, including the $-1$ in $(q^2-1)$, give the upper constant
\begin{equation}\label{eq:BCF}
\overline B(P)
=\frac{P(3+P)}{3(1+P)(2+P)}
+\frac12\log\frac{\pi P(2+P)}{(1+P)^2},
\end{equation}
which equals $\overline B_{\rm eq}(P)+\kappa(P)$ by \eqref{eq:Beq} and \eqref{eq:kappa}.
Combining the $q^2$ coefficients in \eqref{eq:mu3}--\eqref{eq:minval} gives
\[
\begin{aligned}
S(P)
&=\frac12
-\frac{P(3+P)}{3(1+P)(2+P)}
-\frac{P}{2(1+P)^2(2+P)}\\
&=\frac{6+6P+4P^2+P^3}{6(1+P)^2(2+P)}.
\end{aligned}
\]
Thus $S(P)$ is not only the standardized third cumulant: it also includes the optimization of the auxiliary output variance at order $n^{-1/2}$.
The matching achievability calculation obtains the same coefficient through a Cornish--Fisher expansion of the relevant noncentral-$t$ quantile \cite[Sec.~VI-A]{YKE}.

\section{Channel model and definitions} \label{sec:channelmodel}

Consider the real AWGN channel
\[
\bm Y=\bm X+\bm Z,\qquad \bm Z\sim\mathcal N(\bm 0,I_n),
\]
where boldface letters denote vectors in $\mathbb R^n$, capital if random, and $I_n$ is the identity matrix. Moreover, $y_i$ is the $i$th coordinate of $\bm y$, whereas $\bm x_m$ is the $m$th codeword.
For a codebook $\mathcal C=\{\bm x_1,\ldots,\bm x_M\}\subset\mathbb{R}^n$ and decoding regions
$\mathcal{D}=\{\mathscr D_1,\ldots,\mathscr D_M\}$ forming a measurable partition of $\mathbb{R}^n$, define
\[
\begin{aligned}
\varepsilon_m(\mathcal C,\mathcal D)
&=\Pr\{\bm Y\notin \mathscr D_m\mid \bm X=\bm x_m\}\\
&=1-\int_{\mathscr D_m}\frac{e^{-\|\bm y-\bm x_m\|^2/2}}{(2\pi)^{n/2}}\,d\bm y.
\end{aligned}
\]
Then
\[
\begin{aligned}
&M^*_{\max}(n,\varepsilon,P)=\max\Bigl\{M:\ \exists\,\mathcal C,\mathcal D,\\
&\|\bm x_m\|^2\le nP,m=1,\ldots,M,\frac1M\sum_{m=1}^M\varepsilon_m(\mathcal C,\mathcal D)\le\varepsilon\Bigr\}.
\end{aligned}
\]

For a fixed codebook and equiprobable messages, ML decoding is optimal.
Its regions are the Voronoi cells, and the conditional error can be written directly in terms of the codewords:
\begin{equation}\label{eq:voronoi}
\varepsilon_m(\mathcal C)
=\Pr\left[
\bigcup_{j\ne m}
\left\{\bm Z^{\mathsf T}(\bm x_j-\bm x_m)\ge\frac{\|\bm x_j-\bm x_m\|^2}{2}\right\}
\right].
\end{equation}
Only those $j$ whose cells share a Voronoi facet with the cell of $\bm x_m$ are geometrically active.
Equation~\eqref{eq:voronoi} is a correlated Gaussian union; a literal union bound over an exponential codebook is generally uninformative.

\section{Improved constants}\label{sec:improved}

This section contains the main results.
Section~\ref{sec:notation} introduces the notation and the properties of the angle between the output and the transmitted codeword that are used throughout (Lemma~\ref{lem:angle}).
Section~\ref{sec:conepack} extends Shannon's cone-packing converse to maximal-power codes (Theorem~\ref{thm:cone} and Corollary~\ref{cor:stable}), which removes the converse loss $\kappa(P)$.
Section~\ref{sec:rsc} evaluates the exact error probability of random spherical codes and shows that the achievability loss is $\gamma_{\rm E}$ rather than one nat (Theorem~\ref{thm:gamma}).
Section~\ref{sec:constants} collects the resulting constants and compares them with numerical evaluations of the bounds.

\subsection{Notation}\label{sec:notation}

Let $R=\sqrt{nP}$, $\bm e_1=(1,0,\ldots,0)^{\mathsf T}\in\mathbb{R}^n$, $P_{\bm x}=\mathcal N(\bm x,I_n)$ for $\bm x\in\mathbb R^n$, and $P_r=P_{r\bm e_1}$ for $r\ge0$.
Let $\omega_n(\theta)$ be the normalized surface measure of a spherical cap of half-angle $\theta$ on the sphere $S^{n-1}$:
$$
\omega_n(\theta)=\frac{\int_0^\theta\sin^{n-2}t\,dt}{\int_0^\pi\sin^{n-2}t\,dt}
=\frac{\Gamma(\frac n2)}{\sqrt\pi\,\Gamma(\frac{n-1}2)}\int_0^\theta\sin^{n-2}t\,dt,
$$
for $\theta\in[0,\pi]$.
For $\bm Y\sim P_R$ let $\Theta$ be the angle between $\bm Y$ and $\bm e_1$, define $\theta^*_n(e)$ by $\Pr[\Theta\le\theta^*_n(e)]=1-e$ for $e\in(0,1)$, and write $\theta^*=\theta^*_n(\varepsilon)$ for short.
Shannon's cone-packing bound for equal-energy codes \cite{Shannon59} is
\[
M^*_{\rm eq}(n,\varepsilon,P)\le M_{\rm cone}(n,\varepsilon,P)
:=\frac1{\omega_n(\theta^*_n(\varepsilon))},
\]
and, by \cite[Sec.~VI-C]{YKE} and \eqref{eq:Beq},
\begin{equation}\label{eq:coneexp}
\begin{aligned}
\log M_{\rm cone}(n,\varepsilon,P)&=nC(P)-\sqrt{nV(P)}\,q+\frac12\log n\\
&+S(P)q^2+\overline B_{\rm eq}(P)+O(n^{-1/2}).
\end{aligned}
\end{equation}
Since $\cos\Theta=\frac{R+Z_1}{\|\bm Y\|}\to\sqrt{\frac{P}{1+P}}$ in probability, for every fixed $\varepsilon\in(0,1)$
\begin{equation}\label{eq:costheta}
\cos\theta^*_n(\varepsilon)\to\sqrt{\frac P{1+P}} .
\end{equation}
Throughout, $n$ is large enough that $\cos\theta^*>0$, and
\[
c=R\cos\theta^* .
\]
Below, $\mathsf c,\mathsf C$ (possibly with subscripts) denote positive constants independent of $n$, not to be confused with $c$ and $C(P)$.

\begin{lemma}\label{lem:angle}
Let $0<\theta_{\min}<\theta_0=\arccos\sqrt{\frac{P}{1+P}}<\theta_{\max}<\frac\pi2$, $0<\varepsilon_1\le\varepsilon_2<1$, and $\mathcal{G}=\{\Theta\in[\theta_{\min},\theta_{\max}]\}$.
For all large $n$:
\emph{(i)} $\Pr[\mathcal{G}^c]\le e^{-\mathsf c_0n}$, and $\theta^*_n(e)\in[\theta_{\min},\theta_{\max}]$ for all $e\in[\varepsilon_1,\varepsilon_2]$;
\emph{(ii)} $\Theta$ has a positive continuous density $p_\Theta$, with $p_\Theta\le\mathsf C\sqrt n$ on $[\theta_{\min},\theta_{\max}]$ and $p_\Theta(\theta^*_n(e))\ge\mathsf c\sqrt n$ for all $e\in[\varepsilon_1,\varepsilon_2]$;
\emph{(iii)} $\lambda(\theta)=\frac{d}{d\theta}\log\omega_n(\theta)$ satisfies
\[
\lambda(\theta)=(n-1)\cot\theta\,\bigl(1+O(n^{-1})\bigr)
\]
uniformly on $[\theta_{\min},\theta_{\max}]$.
\end{lemma}

\begin{proof}
Write $\bm Y=R\bm e_1+\bm Z$, $Z_1=\bm Z^{\mathsf T}\bm e_1$, and $W=\|\bm Z-Z_1\bm e_1\|$, so that $Z_1\sim\mathcal N(0,1)$ and $W\sim\chi_{n-1}$ are independent and $\cot\Theta=\frac{R+Z_1}W$.

(i) Since $\cot\theta_{\max}<\sqrt P<\cot\theta_{\min}$ and $\frac{R+Z_1}W\to\sqrt P$, the Chernoff bounds for $Z_1$ and $W^2$ yield $\Pr[\mathcal{G}^c]\le e^{-\mathsf c_0n}$.
Since $\Pr[\Theta\le\theta^*_n(e)]=1-e$, $\theta^*_n$ is nonincreasing in $e$, and the second claim follows from \eqref{eq:costheta} at $\varepsilon_1$ and $\varepsilon_2$.

(ii) Given $W=w$, $\Theta=\theta$ iff $Z_1=z_\theta(w):=w\cot\theta-R$, and $|\frac{dZ_1}{d\theta}|=\frac{w}{\sin^2\theta}$; hence
\[
p_\Theta(\theta)=\frac{\mathbb E[\varphi(z_\theta(W))\,W]}{\sin^2\theta}.
\]
The upper bound follows from $\varphi\le1$ and $\mathbb E W\le\sqrt n$.
For the lower bound, write $z_{\theta^*_n(e)}(W)=\xi_n\cot\theta^*_n(e)+b_n(e)$ with $\xi_n=W-\sqrt{n-1}$ and $b_n(e)=\sqrt{n-1}\cot\theta^*_n(e)-R$.
The sequence $\xi_n$ is tight, $\cot\theta^*_n(e)$ is bounded by (i), and $\Pr[Z_1\ge z_{\theta^*_n(e)}(W)]=1-e\in[1-\varepsilon_2,1-\varepsilon_1]$.
Hence, $\sup_e|b_n(e)|$ is bounded: otherwise this probability would tend to $0$ or $1$ along a subsequence.
As a consequence, $\Pr[|z_{\theta^*_n(e)}(W)|\le k,\ W\ge\frac{\sqrt{n}}{2}]\ge\mathsf c$ for a fixed $k$, uniformly in $e$, and $p_\Theta(\theta^*_n(e))\ge\mathsf c\sqrt n$.

(iii) $\omega_n(\theta)=I(\theta)/I(\pi)$ with $I(\theta)=\int_0^\theta\sin^{n-2}t\,dt$, so $\lambda=\sin^{n-2}\theta/I(\theta)$.
Let $s(\theta)=\sin^{n-1}\theta/((n-1)\cos\theta)$.
Integrating $(\sin^{n-2}t)\cdot\cos t\cdot(1/\cos t)$ by parts and using $\sin^2t/\cos^2t\le\tan^2\theta$ for $t\le\theta<\pi/2$ gives
$s(\theta)/(1+\tan^2\theta/(n-1))\le I(\theta)\le s(\theta)$, which is the claim.
\end{proof}

\subsection{Cone packing under the maximal-power constraint}\label{sec:conepack}

Let $Q^*$ be the probability measure on $\mathbb{R}^n$ with density
\[
q^*(\bm y)=K^{-1}\exp\Bigl(-\frac{\|\bm y\|^2}2+c\|\bm y\|\Bigr),
\]
$K$ being the normalizing constant.
$Q^*$ is rotation invariant, so $\beta_\alpha(\mathcal N(\bm x,I_n),Q^*)$ depends on $\bm x$ only through $\|\bm x\|$; write $\beta^*_\alpha(r)=\beta_\alpha(P_r,Q^*)$.

\begin{lemma}\label{lem:mono}
\emph{(i)} $\beta^*_{1-\varepsilon}(R)=\omega_n(\theta^*)$.
\emph{(ii)} For every $\alpha\in[0,1]$, $r\mapsto\beta^*_\alpha(r)$ is nonincreasing on $[c,\infty)$.
\end{lemma}

\begin{proof}
For $r>0$, expanding $\|\bm y-r\bm e_1\|^2=\|\bm y\|^2-2ry_1+r^2$ in the density of $P_r$ gives
\[
\frac{dP_r}{d\bm y}(\bm y)=(2\pi)^{-n/2}\exp\Bigl(-\frac{\|\bm y\|^2}{2}+ry_1-\frac{r^2}{2}\Bigr).
\]
Dividing by $q^*(\bm y)$, the quadratic terms $-\|\bm y\|^2/2$ cancel, and
\[
\log\frac{dP_r}{dQ^*}(\bm y)=g_r(\bm y)+k_r,\qquad
g_r(\bm y)=r\,y_1-c\|\bm y\| ,
\]
with $k_r=\log K-\frac n2\log(2\pi)-\frac{r^2}{2}$ independent of $\bm y$.
Hence the Neyman--Pearson tests of $P_r$ against $Q^*$ are thresholdings of $g_r$, and the constant $k_r$ is absorbed in the threshold.
The function $g_r$ is real-analytic and nonconstant on $\mathbb{R}^n\setminus\{0\}$, so $g_r(\bm Y)$ has no atoms under $P_r$ or $Q^*$.
Let $\mathcal A_{r,t}=\{\bm y:\ g_r(\bm y)\ge t\}$.
By the Neyman--Pearson lemma, for $\alpha\in(0,1)$ there is $t$ with $P_r(\mathcal A_{r,t})=\alpha$, and then $\beta^*_\alpha(r)=Q^*(\mathcal A_{r,t})$.

(i) For $r=R$, $\mathcal A_{R,0}=\{\bm y:\ y_1/\|\bm y\|\ge\cos\theta^*\}$ is the circular cone of half-angle $\theta^*$ about $\bm e_1$.
Its $P_R$-probability is $1-\varepsilon$ by the definition of $\theta^*$, so $t=0$ is the threshold at level $\alpha=1-\varepsilon$; its $Q^*$-probability is $\omega_n(\theta^*)$ by rotation invariance.

(ii) The cases $\alpha\in\{0,1\}$ are trivial ($\beta^*_0=0$, $\beta^*_1=1$).
Let $\alpha\in(0,1)$, $r_0\ge c$, and let $t$ be such that $P_{r_0}(\mathcal A_{r_0,t})=\alpha$.
For $s\ge0$, since $c\ge0$ and $\|\bm y+s\bm e_1\|-\|\bm y\|\le s$ by the triangle inequality,
\[
\begin{aligned}
g_{r_0}(\bm y+s\bm e_1)-g_{r_0}(\bm y)&=r_0s-c\bigl(\|\bm y+s\bm e_1\|-\|\bm y\|\bigr)\\
&\ge(r_0-c)s\ge0,
\end{aligned}
\]
so $\mathcal A_{r_0,t}+s\bm e_1\subseteq\mathcal A_{r_0,t}$, where $\mathcal A+\bm v=\{\bm y+\bm v:\ \bm y\in\mathcal A\}$.
Equivalently, $\mathcal A_{r_0,t}\subseteq\mathcal A_{r_0,t}-s\bm e_1$.
Hence, for $r=r_0+s$,
\[
P_r(\mathcal A_{r_0,t})=P_{r_0}(\mathcal A_{r_0,t}-s\bm e_1)
\ge P_{r_0}(\mathcal A_{r_0,t})=\alpha .
\]
Thus $\mathcal A_{r_0,t}$ is feasible for $(P_r,Q^*)$ at level $\alpha$, and $\beta^*_\alpha(r)\le Q^*(\mathcal A_{r_0,t})=\beta^*_\alpha(r_0)$.
\end{proof}

\begin{remark}
For equal-energy codes, the optimal auxiliary distribution in the minimax meta-converse is uniform on the output directions, and the resulting bound is cone packing \cite[Sec.~VI-F]{Polyanskiy13}.
Under the maximal-power constraint the rotation group still acts on the channel, so a rotation-invariant auxiliary distribution is natural, but its radial profile is no longer fixed by symmetry.
$Q^*$ is a rotation-invariant choice whose radial tilt $c\|\bm y\|$ makes the Neyman--Pearson region at full energy exactly the cone (Lemma~\ref{lem:mono}(i)) and the test monotone in the codeword energy above $c$ (Lemma~\ref{lem:mono}(ii)).
It is the only such choice: for a rotation-invariant $Q$ with density $f(\|\bm y\|)$, the level sets of $\log\frac{dP_R}{dQ}(\bm y)=R\,y_1-\frac{\|\bm y\|^2}2-\log f(\|\bm y\|)+\text{const}$ include the cone of half-angle $\theta^*$ only if $-\frac{\rho^2}2-\log f(\rho)$ is affine in $\rho$ with slope $-R\cos\theta^*$, i.e., $f(\rho)\propto e^{-\rho^2/2+c\rho}$.
The Gaussian auxiliary distribution in \eqref{eq:mc} is also rotation invariant and monotone in the energy \cite[Lemma~3]{VV}, but its Neyman--Pearson regions are balls rather than cones, which is the source of the loss $\kappa(P)$.
\end{remark}

\begin{lemma}\label{lem:shallow}
Let a code with decoding regions $\mathscr D_m$ and conditional errors $\varepsilon_m$ satisfy $c\le\|\bm x_m\|\le R$ for all $m$ in a nonempty index set $\mathcal S$.
Then
\[
|\mathcal S|\;F\biggl(\frac1{|\mathcal S|}\sum_{m\in\mathcal S}\varepsilon_m\biggr)\le1,
\qquad F(e):=\beta^*_{1-e}(R).
\]
In particular, if all codewords satisfy $c\le\|\bm x_m\|\le R$ and the average error is at most $\varepsilon$, then $M\le M_{\rm cone}(n,\varepsilon,P)$ exactly.
\end{lemma}

\begin{proof}
For each $m$, the indicator $\bm 1_{\mathscr D_m}$ is a test of $P_{\bm x_m}$ against $Q^*$ with $P_{\bm x_m}(\mathscr D_m)=1-\varepsilon_m$.
Hence, $Q^*(\mathscr D_m)\ge\beta_{1-\varepsilon_m}(P_{\bm x_m},Q^*)=\beta^*_{1-\varepsilon_m}(\|\bm x_m\|)$, the equality by rotation invariance.
Since the regions are disjoint, Lemma~\ref{lem:mono}(ii) gives
\[
\begin{aligned}
1&\ge\sum_{m\in\mathcal S}Q^*(\mathscr D_m)
\ge\sum_{m\in\mathcal S}\beta^*_{1-\varepsilon_m}(\|\bm x_m\|)\\
&\ge\sum_{m\in\mathcal S}F(\varepsilon_m)
\ge|\mathcal S|\,F\biggl(\frac1{|\mathcal S|}\sum_{m\in\mathcal S}\varepsilon_m\biggr),
\end{aligned}
\]
the last step by convexity of $\alpha\mapsto\beta_\alpha$.
The final statement follows from Lemma~\ref{lem:mono}(i), since $F$ is nonincreasing.
\end{proof}

\begin{corollary}\label{cor:shells}
A code whose codewords lie on two spheres of radii $R$ and $r$, with $R\cos\theta^*\le r\le R$, and whose average error is at most $\varepsilon$, has at most $M_{\rm cone}(n,\varepsilon,P)$ codewords.
In terms of the energy deficit $s=nP-r^2$, this covers all $s\le nP\sin^2\theta^*\approx nP/(1+P)$.
\end{corollary}

\begin{proof}
All codewords satisfy $c\le\|\bm x_m\|\le R$; apply Lemma~\ref{lem:shallow}.
\end{proof}

Codewords with $\|\bm x_m\|<c$ are handled by a count: by \eqref{eq:costheta}, $c^2/n=P\cos^2\theta^*\to\frac{P^2}{1+P}<P$, so that they are limited by a smaller capacity.

\begin{lemma}\label{lem:deep}
Let $P_0>0$, $\Delta>0$, and $\zeta=\frac{\Delta^2}{2V(P_0)}$.
For all $n$, the number $N$ of codewords of any code with $\|\bm x_m\|\le\sqrt{nP_0}$ and $\varepsilon_m\le1-2e^{-n\zeta}$ satisfies
\[
N\le\exp\bigl(n(C(P_0)+\Delta+\zeta)\bigr).
\]
\end{lemma}

\begin{proof}
Let $Q_G=\mathcal N(\bm 0,(1+P_0)I_n)$, $r_0=\sqrt{nP_0}$, and $\delta=2e^{-n\zeta}$; if $\delta>1$, then $N=0$.
For such $m$, $\bm 1_{\mathscr D_m}$ is a test of $P_{\bm x_m}$ against $Q_G$ with $P_{\bm x_m}(\mathscr D_m)=1-\varepsilon_m\ge\delta$, so $Q_G(\mathscr D_m)\ge\beta_\delta(P_{\|\bm x_m\|},Q_G)\ge\beta_\delta(P_{r_0},Q_G)$, the second inequality by monotonicity in the codeword energy \cite[Lemma~3]{VV}.
Disjointness gives $N\beta_\delta(P_{r_0},Q_G)\le1$.
Let $L=\log(dP_{r_0}/dQ_G)(\bm Y)$ with $\bm Y=r_0\bm e_1+\bm Z\sim P_{r_0}$. Then,
\[
L=nC(P_0)+\frac{nP_0+2r_0Z_1-P_0\|\bm Z\|^2}{2(1+P_0)} .
\]
With the constant $a_0=\frac{P_0}{1+P_0}$, the last term has cumulant generating function $n\psi(t)$, $t\ge0$, where
\[
\psi(t)=\frac{a_0t}2-\frac12\log(1+a_0t)+\frac{a_0(1-a_0)t^2}{2(1+a_0t)}\le\frac{V(P_0)}2t^2,
\]
since $\log(1+x)\ge x-\frac{x^2}2$ for $x\ge0$ and $\frac{a_0^2}2+a_0(1-a_0)=V(P_0)$.
With $\gamma=n(C(P_0)+\Delta)$, the Chernoff bound at $t=\Delta/V(P_0)$ gives $\Pr[L>\gamma]\le e^{-n(t\Delta-\psi(t))}\le e^{-n\zeta}=\delta/2$.
As $\delta\le\Pr[L>\gamma]+e^{\gamma}\beta_\delta(P_{r_0},Q_G)$, we have $\beta_\delta(P_{r_0},Q_G)\ge(\delta/2)e^{-\gamma}=e^{-n\zeta-\gamma}$.
\end{proof}

\begin{theorem}\label{thm:cone}
Fix $P>0$ and $\varepsilon\in(0,1)$.
There is $\zeta>0$, depending only on $P$, such that, for all sufficiently large $n$,
\[
M^*_{\max}(n,\varepsilon,P)\le M_{\rm cone}(n,\varepsilon+\eta_n,P),\qquad\eta_n=3e^{-n\zeta}.
\]
\end{theorem}

\begin{proof}
For $P_0\in(\frac{P^2}{1+P},P)$, let $\Delta=\frac14(C(P)-C(P_0))>0$, $\zeta=\frac{\Delta^2}{2V(P_0)}$, and $\varrho_n=2e^{-n\zeta}$.
As $P_0\to P$, $\Delta\to0$ and $V(P_0)\to V(P)>0$; hence, we can fix $P_0$ such that $\Delta\le2V(P_0)$, i.e., $\zeta\le\Delta$.
By Lemma~\ref{lem:deep}, at most $N_n=e^{n(C(P_0)+2\Delta)}=e^{n(C(P)-2\Delta)}$ codewords satisfy $\|\bm x_m\|\le\sqrt{nP_0}$ and $\varepsilon_m\le1-\varrho_n$.
By \eqref{eq:coneexp}, $\log M_{\rm cone}(n,\varepsilon,P)\ge n(C(P)-\Delta)$ for large $n$, so $N_n/M_{\rm cone}(n,\varepsilon,P)\le e^{-n\Delta}\le e^{-n\zeta}$.

Apply the construction of $Q^*$ with $\varepsilon'_n=\varepsilon+\eta_n$ in place of $\varepsilon$: $\theta^*=\theta^*_n(\varepsilon'_n)$, $c=R\cos\theta^*$,
$F(e)=\beta^*_{1-e}(R)$, so that $F(\varepsilon'_n)=1/M_{\rm cone}(n,\varepsilon'_n,P)$.
Fix $\varepsilon_0\in(\varepsilon,1)$ and take $n$ so large that $\varepsilon'_n\le\varepsilon_0$.
Since $\theta^*_n$ is nonincreasing in the error level,
$\theta^*_n(\varepsilon_0)\le\theta^*_n(\varepsilon'_n)\le\theta^*_n(\varepsilon)$,
so $c\ge R\cos\theta^*_n(\varepsilon)>0$ and $c^2/n\le P\cos^2\theta^*_n(\varepsilon_0)$, which is less than $P_0$ for large $n$ by \eqref{eq:costheta}.
Hence, $c\le\sqrt{nP_0}$.

Consider a maximal-power code with $M$ codewords and average error at most $\varepsilon$, and suppose $M>M_{\rm cone}(n,\varepsilon'_n,P)$; we derive a contradiction.
Partition the indices into
\[
\begin{aligned}
\mathcal S&=\{m:\|\bm x_m\|\ge c\},\\
\mathcal J_1&=\{m:\|\bm x_m\|<c,\ \varepsilon_m\le1-\varrho_n\},\\
\mathcal J_2&=\{m:\|\bm x_m\|<c,\ \varepsilon_m>1-\varrho_n\},
\end{aligned}
\]
and put $\nu=|\mathcal S|/M$, $\mu=|\mathcal J_1|/M$, $\nu'=|\mathcal J_2|/M$.
Since $M_{\rm cone}$ is nondecreasing in the error level, $M>M_{\rm cone}(n,\varepsilon'_n,P)\ge M_{\rm cone}(n,\varepsilon,P)$, so $\mu\le N_n/M\le e^{-n\zeta}$.
The error constraint gives
\[
\varepsilon\ge\nu\,\bar e+\nu'(1-\varrho_n),\qquad
\bar e:=\frac1{|\mathcal S|}\sum_{m\in\mathcal S}\varepsilon_m ,
\]
whence $\nu'\le\varepsilon/(1-\varrho_n)$, $\nu=1-\nu'-\mu>0$ for large $n$, and $\bar e\le e_0:=(\varepsilon-\nu'(1-\varrho_n))/\nu$.
Moreover, $e_0\le1$, because this is equivalent to $\varepsilon+\nu'\varrho_n+\mu\le1$.
By Lemma~\ref{lem:shallow} and monotonicity of $F$,
\[
\frac1M\ge\nu F(\bar e)\ge\nu F(e_0).
\]
$F$ is convex on $[0,1]$ with $F(1)=0$, so $F(\nu e_0+(1-\nu))\le\nu F(e_0)$.
Here
$\nu e_0+1-\nu=\varepsilon+\nu'\varrho_n+\mu\le\varepsilon+\eta_n=\varepsilon'_n$, so
\[
\frac1M\ge F(\varepsilon+\nu'\varrho_n+\mu)\ge F(\varepsilon'_n)
=\frac1{M_{\rm cone}(n,\varepsilon'_n,P)},
\]
contradicting $M>M_{\rm cone}(n,\varepsilon'_n,P)$.
\end{proof}

\begin{corollary}\label{cor:stable}
Let $\varepsilon_0\in(\varepsilon,1)$. For $0\le\eta\le\varepsilon_0-\varepsilon$ and all large $n$,
\[
0\le\log\frac{M_{\rm cone}(n,\varepsilon+\eta,P)}{M_{\rm cone}(n,\varepsilon,P)}\le\mathsf C\sqrt n\,\eta .
\]
Consequently,
\[
\log M^*_{\max}(n,\varepsilon,P)\le\log M_{\rm cone}(n,\varepsilon,P)+O(e^{-\mathsf cn}),
\]
and the upper constant in \eqref{eq:bounds} can be replaced by $\overline B_{\rm eq}(P)=\overline B(P)-\kappa(P)$.
\end{corollary}

\begin{proof}
Apply Lemma~\ref{lem:angle} with $\varepsilon_1=\varepsilon$ and $\varepsilon_2=\varepsilon_0$, and let $\theta_a=\theta^*_n(\varepsilon+\eta)\le\theta_b=\theta^*_n(\varepsilon)$.
Since $p_\Theta$ is positive and continuous, every $\theta\in[\theta_a,\theta_b]$ equals $\theta^*_n(e)$ with $e=\Pr[\Theta>\theta]\in[\varepsilon,\varepsilon+\eta]$.
By Lemma~\ref{lem:angle}(ii), $p_\Theta\ge\mathsf c\sqrt n$ on $[\theta_a,\theta_b]$, so $\eta=\Pr[\theta_a<\Theta\le\theta_b]\ge\mathsf c\sqrt n\,(\theta_b-\theta_a)$.
By Lemma~\ref{lem:angle}(iii), $\lambda\le\mathsf Cn$ on $[\theta_{\min},\theta_{\max}]$, so
\[
\begin{aligned}
\log\frac{M_{\rm cone}(n,\varepsilon+\eta,P)}{M_{\rm cone}(n,\varepsilon,P)}
&=\int_{\theta_a}^{\theta_b}\lambda(\theta)\,d\theta\\
&\le\mathsf Cn(\theta_b-\theta_a)\le\frac{\mathsf C}{\mathsf c}\sqrt n\,\eta .
\end{aligned}
\]
For the second statement, take $\eta=\eta_n=3e^{-n\zeta}$ from Theorem~\ref{thm:cone}, with $\sqrt n\,e^{-n\zeta}=O(e^{-\mathsf cn})$ for every $\mathsf c<\zeta$. The constant follows from \eqref{eq:coneexp} at the fixed level $\varepsilon$, whose remainder is $O(n^{-1/2})$, as in \eqref{eq:bounds}.
\end{proof}

\begin{remark}
Corollary~\ref{cor:stable} needs no uniformity of \eqref{eq:coneexp} in $\varepsilon$: the perturbation of the error level is controlled directly by the density of $\Theta$.
Compared with the Gaussian-auxiliary bound \eqref{eq:mc}, whose constant is $\overline B(P)=\overline B_{\rm eq}(P)+\kappa(P)$ by \eqref{eq:coeff}, Corollary~\ref{cor:stable} improves the upper constant by $\kappa(P)$.
\end{remark}

\begin{remark}
Lemma~\ref{lem:shallow} is consistent with the counterexample of \cite{VV} ($15$-PSK plus the origin beats the $n=2$ cone-packing bound): the origin violates $\|\bm x_m\|\ge c$.
For $n=2$, $M=16$, $R^2=20$, numerical integration over the Voronoi cells gives error $0.3830$ for $16$-PSK, larger values for interlaced two-ring constellations $\{Re^{2\pi ik/8}\}\cup\{re^{2\pi i(k+1/2)/8}\}$, $k=0,\ldots,7$, with $r/R\in[0.9,1)$, and smaller values only for $r/R\le0.8$ (here $\cos\theta^*=\cos(\pi/16)=0.981$).
\end{remark}

\subsection{Random spherical codes without the union bound}\label{sec:rsc}

\begin{proposition}[\cite{Shannon59,Mueller21}]\label{prop:rc}
Let the $M$ codewords be i.i.d.\ uniform on the sphere of radius $R$, with ML decoding.
The ensemble-average error probability is
\begin{equation}\label{eq:RC}
\varepsilon_{\rm RC}(n,M,P)=\mathbb{E}\Bigl[1-\bigl(1-\omega_n(\Theta)\bigr)^{M-1}\Bigr].
\end{equation}
\end{proposition}

\begin{proof}
Given the transmitted codeword $\bm x$ and $\bm Y=\bm y$ at angle $\Theta$ from $\bm x$, a competitor $\bar{\bm x}$ is at least as likely as $\bm x$ iff its angle to $\bm y$ is at most $\Theta$, an event of probability $\omega_n(\Theta)$; the $M-1$ competitors are independent, and ties have probability zero.
\end{proof}

Shannon's bound replaces the integrand of \eqref{eq:RC} by $\min\{1,(M-1)\omega_n(\Theta)\}$.

\begin{theorem}\label{thm:gamma}
Fix $P>0$ and $\varepsilon\in(0,1)$.
Let $M_{\rm RC}(n,\varepsilon,P)$ be the largest $M$ with $\varepsilon_{\rm RC}(n,M,P)\le\varepsilon$.
Then,
\[
\log M_{\rm RC}(n,\varepsilon,P)=\log M_{\rm cone}(n,\varepsilon,P)-\gamma_{\rm E}+o(1).
\]
In particular, there are codes with equal energy $nP$, average error at most $\varepsilon$, and $M=M_{\rm RC}(n,\varepsilon,P)$.
\end{theorem}

\begin{proof}
Apply Lemma~\ref{lem:angle} with $\varepsilon_1=\varepsilon_2=\varepsilon$; $\mathcal{G}$, $W$, $z_\theta$ and $\lambda$ are as there.
Let $K_n=2\log\log n$.

\emph{Step 1 (local flatness of $p_\Theta$).}
Let $|\theta-\theta^*|\le\mathsf CK_n/n$.
On $\{W\le2\sqrt n\}$, $|z_\theta(W)-z_{\theta^*}(W)|\le\tau_n:=\mathsf C'K_n/\sqrt n$, and $\varphi(z+\tau)/\varphi(z)=e^{-z\tau-\tau^2/2}$.
On $\{W\le2\sqrt n,\ |z_{\theta^*}(W)|\le\log n\}$ the ratio of the integrands of $p_\Theta(\theta)$ and $p_\Theta(\theta^*)$ is therefore $1+o(1)$ uniformly; the complementary event contributes at most $\mathbb E[W;W>2\sqrt n]+2\sqrt n\,\varphi(\tfrac12\log n)=o(1)$ to both expectations, which are of order $\sqrt n$ by Lemma~\ref{lem:angle}(ii).
Together with $\sin^2\theta/\sin^2\theta^*=1+O(K_n/n)$, this gives $p_\Theta(\theta)/p_\Theta(\theta^*)\to1$ uniformly in the window.

\emph{Step 2 (from $\Theta$ to $U$).}
For $a\ge0$, let $M-1=e^{-a}M_{\rm cone}(n,\varepsilon,P)$ (a real number for now) and
\[
U=\log\bigl((M-1)\omega_n(\Theta)\bigr)=\log\frac{\omega_n(\Theta)}{\omega_n(\theta^*)}-a .
\]
$U$ is a strictly increasing function of $\Theta$, $U=-a$ iff $\Theta=\theta^*$, and $dU/d\Theta=\lambda(\Theta)\ge\mathsf cn$ on $[\theta_{\min},\theta_{\max}]$ by Lemma~\ref{lem:angle}(iii).
Put $f_n=p_\Theta(\theta^*)/\lambda(\theta^*)$, so $f_n\asymp n^{-1/2}$ by Lemma~\ref{lem:angle}(ii),(iii).
Then: (i) $\Pr[U\in\mathcal I,\ \mathcal{G}]\le\mathsf Cn^{-1/2}|\mathcal I|$ for every interval $\mathcal I$, by Lemma~\ref{lem:angle}(ii); (ii) the window $|u|\le K_n+a$ corresponds to $|\theta-\theta^*|\le\mathsf C(K_n+a)/n$, which lies in $[\theta_{\min},\theta_{\max}]$ for large $n$, and on it $p_U(u)=p_\Theta/\lambda=f_n(1+o(1))$ uniformly, by Step~1 and Lemma~\ref{lem:angle}(iii).

\emph{Step 3 (reduction to $\mathbb E[h(U)]$).}
Let $h(u)=1-e^{-e^u}$. Since $-\frac{\omega}{1-\omega}\le\log(1-\omega)\le-\omega$, with $\omega=\omega_n(\Theta)$ and $t=(M-1)\omega=e^U$, $e^{-t/(1-\omega)}\le(1-\omega)^{M-1}\le e^{-t}$, so that
\[
0\le e^{-t}-(1-\omega)^{M-1}\le te^{-t}\frac{\omega}{1-\omega}\le\frac{\omega}{1-\omega}.
\]
On $\{\Theta\le\theta_{\max}\}$, $\frac{\omega}{1-\omega}\le2\omega_n(\theta_{\max})\le e^{-\mathsf c_1n}$, by $I(\theta_{\max})\le s(\theta_{\max})$ from the proof of Lemma~\ref{lem:angle} and $I(\pi)=\sqrt\pi\,\Gamma(\frac{n-1}2)/\Gamma(\frac n2)\ge\mathsf c\,n^{-1/2}$; otherwise, the difference is at most one.
Hence, $\varepsilon_{\rm RC}=\mathbb E[h(U)]+O(e^{-\mathsf cn})$.

\emph{Step 4 (the constant $\gamma_{\rm E}$).}
Write $\mathbb E[h(U)]=\Pr[U>0]+\mathbb E[g(U)]$ with $g(u)=h(u)-\bm 1\{u>0\}$, so that $|g|\le1$, $0\le g(u)\le e^u$ for $u\le0$, and $|g(u)|\le e^{-e^u}$ for $u>0$.
Since $\theta^*$ stays at a fixed positive distance from $\theta_{\min}$ and $\theta_{\max}$, Step~2(ii) gives $\{|U|\le K_n+a\}\subseteq \mathcal{G}$ for large $n$.

\emph{Main term.}
By the definition of $\theta^*$, $\Pr[U>-a]=\Pr[\Theta>\theta^*]=\varepsilon$, so by Step~2(ii)
\[
\Pr[U>0]=\varepsilon-\int_{-a}^0p_U(u)\,du=\varepsilon-af_n\bigl(1+o(1)\bigr).
\]

\emph{Decomposition.}
Split $\mathbb E[g(U)]$ over the four events $\mathcal{G}^c$, $\mathcal{G}\cap\{|U|\le K_n\}$, $\mathcal{G}\cap\{U>K_n\}$ and $\mathcal{G}\cap\{U<-K_n\}$.

\emph{Outer region.}
$|\mathbb E[g(U);\mathcal{G}^c]|\le\Pr[\mathcal{G}^c]\le e^{-\mathsf c_0n}$.

\emph{Window.}
By Step~2(ii) and $\int_{\mathbb R}|g|<\infty$,
\[
\begin{aligned}
\mathbb E[g(U);|U|\le K_n]&=f_n\Bigl(\int_{-K_n}^{K_n}g+o(1)\Bigr)\\
&=f_n(\gamma_{\rm E}+o(1)),
\end{aligned}
\]
where
\[
\begin{aligned}
\int_{\mathbb R}g&=\int_{-\infty}^{0}\bigl(1-e^{-e^u}\bigr)du-\int_0^\infty e^{-e^u}du\\
&=\int_0^1\frac{1-e^{-t}}t\,dt-\int_1^\infty\frac{e^{-t}}t\,dt=\gamma_{\rm E} .
\end{aligned}
\]

\emph{Upper tail.}
$|\mathbb E[g(U);\mathcal{G},U>K_n]|\le e^{-e^{K_n}}=e^{-(\log n)^2}$.

\emph{Lower tail.}
By Step~2(i), $U$ has density at most $\mathsf Cn^{-1/2}$ on $\mathcal G$, so
\[
\mathbb E\bigl[e^U;\mathcal{G},U<-K_n\bigr]\le\frac{\mathsf C}{\sqrt n}\int_{-\infty}^{-K_n}e^u\,du=\frac{\mathsf C\,e^{-K_n}}{\sqrt n}.
\]
The outer region and both tails are $o(n^{-1/2})$.
Collecting terms, and since $f_n\asymp n^{-1/2}$, for every fixed $a\ge0$
\begin{equation}\label{eq:RCexp}
\varepsilon_{\rm RC}=\varepsilon-f_n\bigl(a-\gamma_{\rm E}+o(1)\bigr).
\end{equation}

\emph{Conclusion.}
Let $0<\eta<\gamma_{\rm E}$. By \eqref{eq:RCexp}, for $n\ge n_0(\eta)$, $\varepsilon_{\rm RC}<\varepsilon$ at $a=\gamma_{\rm E}+\eta$ and $\varepsilon_{\rm RC}>\varepsilon$ at $a=\gamma_{\rm E}-\eta$.
The integrand of \eqref{eq:RC} is nondecreasing in the real variable $M$, so that
\[
e^{-\gamma_{\rm E}-\eta}M_{\rm cone}\le M_{\rm RC}\le1+e^{-\gamma_{\rm E}+\eta}M_{\rm cone},
\]
where the lower bound holds for the integer $M_{\rm RC}$ because $M_{\rm RC}\ge\lfloor1+e^{-\gamma_{\rm E}-\eta}M_{\rm cone}\rfloor$.
Since $M_{\rm cone}\to\infty$ and $\eta$ is arbitrary, the first claim follows.
Some codebook in the ensemble has average error at most the ensemble average, which gives the second.
\end{proof}

\begin{remark}
The value of $f_n$ cancels: only its order $n^{-1/2}$ and the local flatness of the density of $U$ on the $O(1)$ scale are used.
Theorem~\ref{thm:gamma} concerns the ensemble average and leaves open the performance of individual realizations.
With $\min\{1,e^u\}$ in place of $h$, $\int_{\mathbb R}g=\int_{-\infty}^0e^u\,du=1$, which is the one nat in $\underline B=\overline B_{\rm eq}-1$; see \eqref{eq:coeff}.
\end{remark}

\subsection{Resulting constants}\label{sec:constants}

With the notation of \eqref{eq:bounds}, the constants are as follows.
\[
\begin{array}{ll}
\text{upper, \cite{YKE}, \eqref{eq:mc}} & \overline B_{\rm eq}+\kappa(P) \\
\text{upper, Corollary~\ref{cor:stable}} & \overline B_{\rm eq} \\
\text{lower, Theorem~\ref{thm:gamma}} & \overline B_{\rm eq}-\gamma_{\rm E} \\
\text{lower, \cite{YKE}} & \overline B_{\rm eq}-1
\end{array}
\]
The width of the maximal-power bracket is thus reduced from $1+\kappa(P)$ to $\gamma_{\rm E}$:
\[
\log M_{\rm cone}-\gamma_{\rm E}+o(1)\le\log M^*_{\max}\le\log M_{\rm cone}+O(e^{-\mathsf cn}),
\]
with all quantities evaluated at $(n,\varepsilon,P)$.

\textit{Numerical check}: for a bound giving the code size $M_{\rm b}(n)$, let
\[
\hat B_{\rm b}(n)=\log M_{\rm b}(n)-\Bigl(nC-\sqrt{nV}\,q+\tfrac12\log n+Sq^2\Bigr)
\]
be its constant term.
Table~\ref{tab:num} reports, for $P=100$ ($20$~dB) and $\varepsilon=0.1$, $\hat B_{\rm cone}$ (cone-packing bound $M_{\rm cone}$), $\hat B_{\rm G}$ (Gaussian-auxiliary bound \eqref{eq:mc} with $\sigma_n^2$ optimized numerically), and the gaps $\Delta_{\rm Sh}=\log M_{\rm cone}-\log M_{\rm Sh}$ and $\Delta_{\rm RC}=\log M_{\rm cone}-\log M_{\rm RC}$, where $M_{\rm Sh}$ and $M_{\rm RC}$ are the largest $M$ for which, respectively, Shannon's bound $\mathbb E[\min\{1,(M-1)\omega_n(\Theta)\}]$ and the exact random-coding error \eqref{eq:RC} do not exceed $\varepsilon$.
The row ``extrap.'' extrapolates linearly in $n^{-1/2}$ from $n=800,1600$; the row ``theory'' gives the limits predicted by \eqref{eq:Beq}, \eqref{eq:kappa}, \cite[Th.~5]{YKE}, and Theorem~\ref{thm:gamma}.
The gap $\hat B_{\rm G}-\hat B_{\rm cone}$ approaches $\kappa(100)\approx1.476$ nats.

\begin{table}[t]
\caption{Constant terms and gaps (in nats) for $P=100$, $\varepsilon=0.1$; theoretical limits: $\overline B_{\rm eq}$, $\overline B$, $1$, $\gamma_{\rm E}$}
\label{tab:num}
\centering
\begin{tabular}{rcccc}
\hline
$n$ & $\hat B_{\rm cone}$ & $\hat B_{\rm G}$ & $\Delta_{\rm Sh}$ & $\Delta_{\rm RC}$\\
\hline
 100 & $-0.5620$ & 0.8758 & 1.0942 & 0.7311\\
 200 & $-0.5638$ & 0.8838 & 1.0663 & 0.6857\\
 400 & $-0.5653$ & 0.8898 & 1.0466 & 0.6535\\
 800 & $-0.5666$ & 0.8942 & 1.0327 & 0.6309\\
1600 & $-0.5676$ & 0.8975 & 1.0230 & 0.6150\\
\hline
extrap. & $-0.5700$ & 0.9055 & 0.9996 & 0.5766\\
theory  & $-0.5701$ & 0.9056 & 1 & 0.5772\\
\hline
\end{tabular}
\end{table}

\section{Discussion}\label{sec:implications}

By Corollary~\ref{cor:shells}, adding codewords on an inner shell of radius $r\ge R\cos\theta^*$ cannot beat the cone-packing bound. Below this radius, Lemma~\ref{lem:deep} shows that the number of codewords decoded correctly with probability at least $2e^{-n\zeta}$, for some $\zeta>0$, is exponentially small relative to $M_{\rm cone}$. By Corollary~\ref{cor:stable}, the cone-packing bound thus extends to maximal-power codes with a loss smaller than any power of $1/n$. The remaining $\gamma_{\rm E}$ gap can be narrowed by a better code or a tighter converse. For equal-energy codes, the converse of \cite{Mergen26} reduces it to about $0.524$ nats; whether this improvement extends to maximal-power codes is open.

\section*{Acknowledgment}
This work was carried out by the author with the assistance of AI agents in all its parts.

\bibliographystyle{IEEEtran}
\bibliography{refs_v7}

\end{document}